# FAST AND PHYSICALLY VALIDATED FOURIER NEURAL OPERATOR SURROGATE FOR SKYRMION BREATHING DYNAMICS

**Saadi Sabyasachi[1], Md Mahadi Rajib[1,2], Jayasimha Atulasimha[1,3]**

[1] Department of Mechanical and Nuclear Engineering, Virginia Commonwealth University, Richmond, VA 23284, USA.
[2] Whiting School of Engineering, Johns Hopkins University, MD 21218, USA.
[3] Department of Electrical and Computer Engineering, Virginia Commonwealth University, Richmond, VA 23284, USA.

## Abstract

Micromagnetic simulations based on the Landau–Lifshitz–Gilbert (LLG) equation are essential for modeling the magnetization dynamics of spintronic devices. However, it is computationally quite expensive, which limits rapid device modeling. Machine learning approaches are increasingly explored to accelerate micromagnetic simulations. Nevertheless, complex full-field magnetization prediction in response to time-varying inputs remains comparatively underexplored. Here, we develop a Fourier Neural Operator (FNO) based machine learning model that learns the complete magnetization evolution of skyrmion breathing dynamics under a time-varying perpendicular magnetic anisotropy (PMA). The model is trained on drive frequencies of 10, 20, 30 and 40 MHz and evaluated on two held-out interpolated frequencies (25 and 35 MHz). The predicted magnetization dynamics are evaluated using skyrmion radius, topological charge, and total energy. To improve the accuracy of predicted magnetization configurations, we introduce a physics-informed loss formulation incorporating domain-wall fidelity. Furthermore, a domain-wall intersection-over-union (IoU)-based criterion is developed to quantify the reliable autoregressive prediction horizon. Within the defined rollout horizons, the mean absolute percentage errors (MAPE) between the predicted and ground-truth values were 0.24% ± 0.16% and 0.27% ± 0.22% for skyrmion radius, 0.08% ± 0.04% and 0.07% ± 0.03% for topological charge, and 0.16% ± 0.11% and 0.25% ± 0.19% for total magnetic energy at 25 and 35 MHz, respectively. The proposed surrogate achieves approximately 240× computational speedup compared with MuMax3. It demonstrates strong potential to significantly accelerate micromagnetic modeling of spintronic devices.

## Introduction

Micromagnetic simulation of the Landau–Lifshitz–Gilbert (LLG) equation[1] is an integral component for the study of spintronic systems. The LLG equation, which governs the magnetization dynamics, is expressed as follows:

$$\frac{d\vec{m}}{dt} = -\gamma \vec{m} \times \vec{H}_{eff} - \lambda \vec{m} \times \left(\vec{m} \times \vec{H}_{eff}\right) \tag{1}$$

Here $\vec{m}$ is the magnetization vector, $\vec{H}_{eff}$ the effective field, $\gamma$ the electron gyromagnetic ratio, and $\lambda$ a phenomenological damping parameter[2]. The effective magnetic field comprises several components: the external field $\vec{H}_{ext}$, the anisotropy field $\vec{H}_{aniso}$ arising from magnetocrystalline energy, the demagnetizing field $\vec{H}_{demag}$ from magnetostatic interaction, and the exchange field $\vec{H}_{exch}$ due to Heisenberg exchange interaction[2]. In systems lacking inversion symmetry and with strong spin-orbit coupling (e.g., heavy-metal/ ferromagnet interfaces), the Dzyaloshinskii–Moriya interaction[3] contributes an additional field $\vec{H}_{DMI}$, which can favor chiral textures such as domain walls and skyrmions[4]. Thus $\vec{H}_{eff}$ is expressed as follows:

$$\vec{H}_{eff} = \vec{H}_{ext} + \vec{H}_{aniso} + \vec{H}_{demag} + \vec{H}_{exch} + \vec{H}_{DMI} \tag{2}$$

The LLG equation is commonly solved numerically using finite-difference method (FDM) or finite-element method (FEM)[2]. Demagnetizing-field computation dominates the computation cost. Accordingly, several recent works have targeted machine learning based surrogate models to approximate $\vec{H}_{demag}$. For instance, NeuralMAG[2] applied a U-Net while MagneX[5] incorporated a Fourier Neural Operator (FNO)[6]. These approaches primarily accelerate the computation of the demagnetizing field rather than replacing the LLG solver itself.

Some studies have also explored machine learning approaches for different aspects of micromagnetic modeling. For example, dimensionality reduction techniques, including low-rank kernel methods[7] and convolutional autoencoders[8], have been employed to develop reduced-order representations of magnetization dynamics. Other studies have investigated physics-informed neural networks for micromagnetic energy minimization and magnetostatic field computation[9–11] while neural ordinary differential equations[12] (NODEs) have been explored for modeling and predicting magnetization dynamics[13,14], alongside related approaches[15–17] . Despite these advances, complex full-field magnetization prediction in response to time-varying inputs remains comparatively underexplored.

In this work, we use a magnetic skyrmion as a model system to study the spatiotemporal evolution of the full magnetization field under time-varying external stimuli. A skyrmion[18] is a nanoscale, topologically nontrivial spin texture in which the local magnetization rotates from one orientation at the skyrmion core to the opposite orientation in the surrounding magnetic background[4,19,20]. Its stability generally results from the competition among exchange interaction, perpendicular magnetic anisotropy, demagnetization energy, and the Dzyaloshinskii–Moriya interaction (DMI)[4,19]. Because skyrmions can be stabilized at nanometer dimensions and manipulated by electrical stimuli, they have attracted considerable interest for energy-efficient memory, logic, and neuromorphic computing[21–24].

An important dynamical mode of a confined skyrmion is breathing[25,26], in which the skyrmion radius periodically expands and contracts while maintaining its localized topological spin texture[27,28]. Breathing can be excited by a time-dependent modulation of perpendicular magnetic anisotropy, for example through voltage-controlled magnetic anisotropy (VCMA)[28–30] or voltage-generated localized strain[24]. Understanding skyrmion breathing dynamics is of considerable interest because of its potential applications in skyrmion-based memory and neuromorphic computing devices[21–24,27,31,32].

In this work, we develop a Fourier Neural Operator (FNO)-based surrogate model to predict the full-field magnetization dynamics of skyrmion breathing under time-varying perpendicular uniaxial magnetic anisotropy. The full-field magnetization dynamics generated using MuMax3[33] serves as the ground truth for training and evaluating the surrogate model. Beyond adopting an FNO architecture for magnetization prediction, we introduce a physics-informed loss function incorporating domain-wall fidelity to improve the accuracy of predicted magnetization dynamics. Furthermore, we develop a domain-wall intersection-over-union (IoU)-based criterion to quantify the reliable autoregressive prediction horizon. The model is evaluated at unseen excitation frequencies using skyrmion radius, topological charge, and total magnetic energy. It achieves approximately 240× computational speedup compared with MuMax3.

# Results

## Full-field prediction of skyrmion breathing dynamics with FNO

For both the training and inference datasets, the skyrmion was driven by a time-varying sinusoidal modulation of the uniaxial magnetic anisotropy, representing the effect of voltage-generated localized strain through piezoelectric deformation and magnetoelastic coupling[24], as expressed in Eq. (3).

$$K_{u1}(t) = K_{u0} - \Delta K_u \cos(2\pi f t) \tag{3}$$

Here, $K_{u0} = 1.0925 \times 10^6 \, Jm^{-3}$ is the baseline perpendicular uniaxial anisotropy constant and $\Delta K_u = 7.5 \times 10^3 \, Jm^{-3}$ represents the time-dependent modulation. The FNO was trained for four different frequencies: $f_1 = 10, f_2 = 20, f_3 = 30$ and $f_4 = 40 \, MHz$. Each frequency was applied for 1 μs. The magnetization field vectors are stored every 1 ns with Mumax3 with OVF files (Open Vector Format). Unseen frequencies of $f_5 = 25 \, MHz$ and $\mathrm{f}_6 = 35 \, \mathrm{MHz}$ were used to evaluate interpolation generalization. We also evaluated the model for an extrapolated frequency of $f_7 = 50 \, MHz$. MuMax3 simulations were performed sequentially at all the specified frequencies, with a simulation duration of 1 μs for each frequency.

The machine learning model was used to predict magnetization vector field at the next step, with temporal step size = 1 ns. Progressively, the model predicts next steps using current magnetization states. Fig. 1 shows a representative skyrmion magnetization vector field (parameters of the skyrmion are detailed in the Methods section).

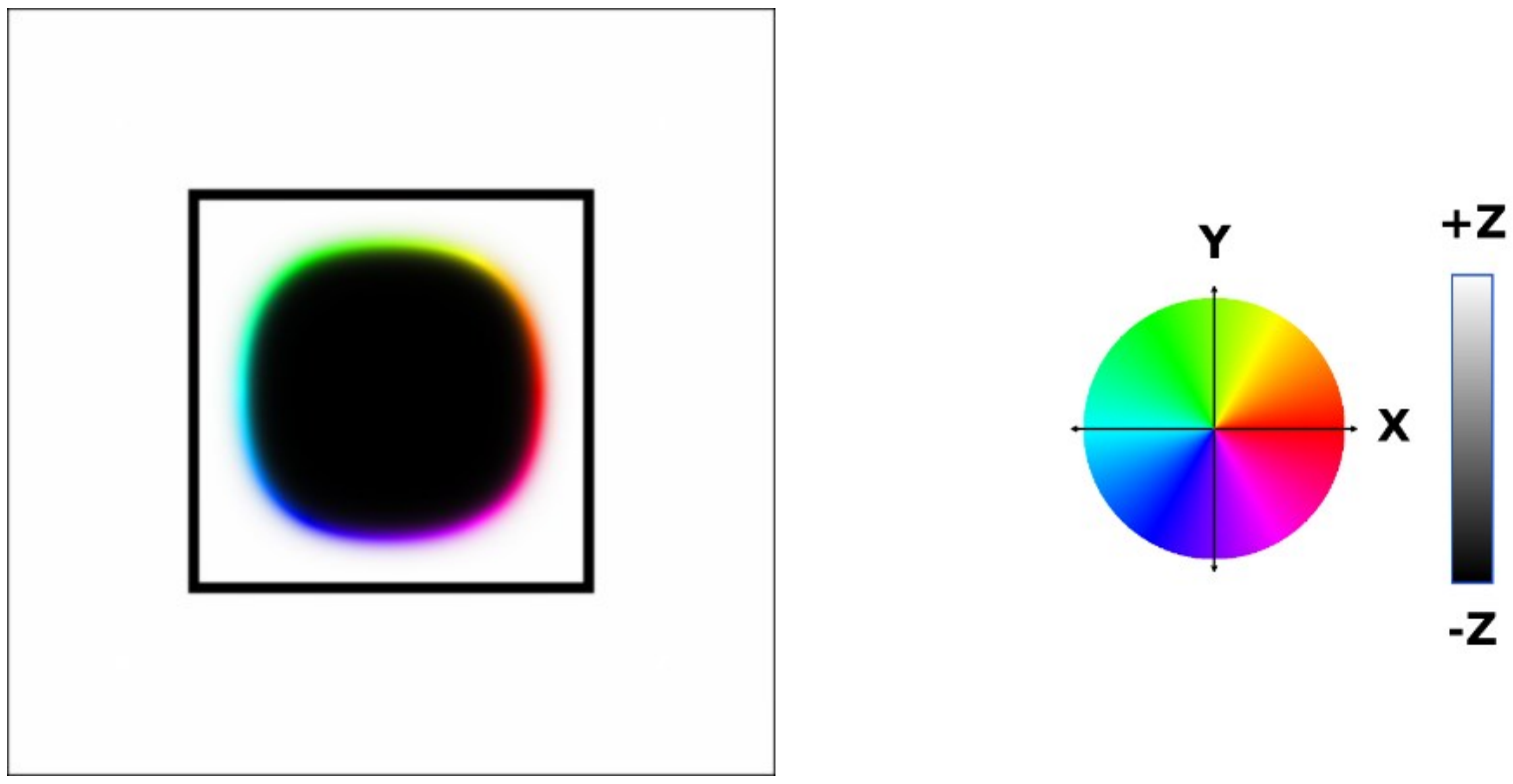

Fig. 1: Representative skyrmion magnetization

We considered an isolated skyrmion in a discontinuous single-layer thin film (Figs. 1 and 2). The full computational domain in MuMax3 was defined as 1000 nm × 1000 nm × 1 nm. The skyrmion was confined to a smaller rectangular region of 500 nm × 498 nm × 1 nm, defined as the inner mask for the FNO. The FNO operated on this region as a two-dimensional spatial field (500 nm × 498 nm) to reduce training memory requirements. Detailed explanation is provided in the Methods section.

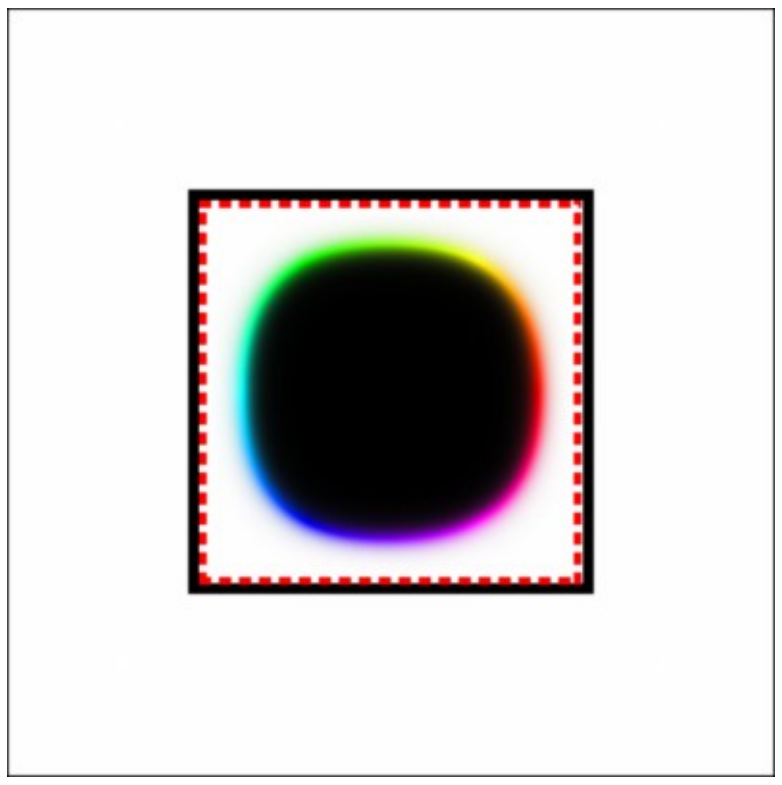

Fig. 2: Inner mask region is demonstrated with a red dashed rectangle

For breathing of skyrmion at $f_5 = 25\ MHz$, Fig. 3 illustrates the magnetization dynamics predicted by the FNO in comparison to the MuMax3 ground truth along with skyrmion radius (R). The simulation starts at $\mathrm{t} = \mathrm{T}$ with the skyrmion at its largest state and depicts its evolution to the smallest state at $\mathrm{t} = \mathrm{T} + 20\mathrm{ns}$ and return to the largest state at $\mathrm{t} = \mathrm{T} + 40ns.$

| Time | MuMax3 ground truth | FNO surrogate |
| --- | --- | --- |
| t=T (MuMax3 ground truth; largest skyrmion) | 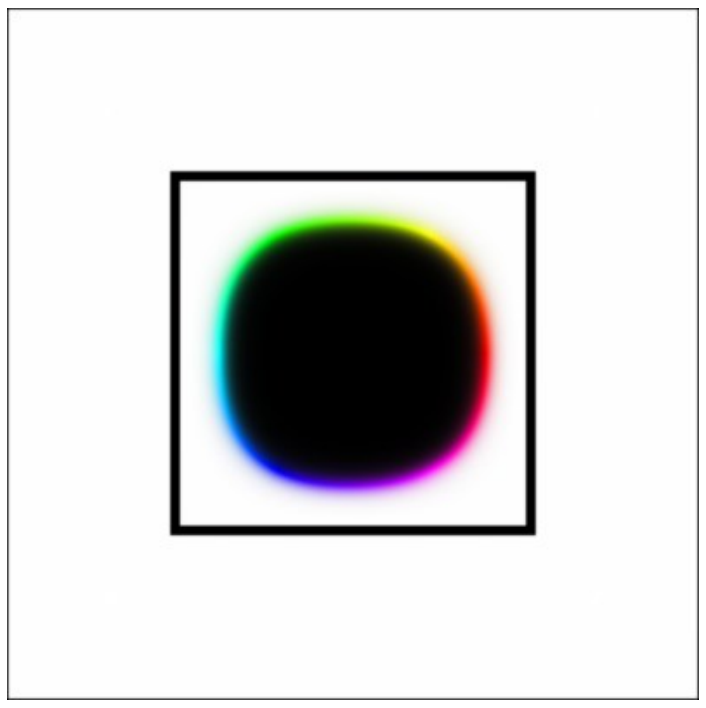<br>R= 198.60 nm | 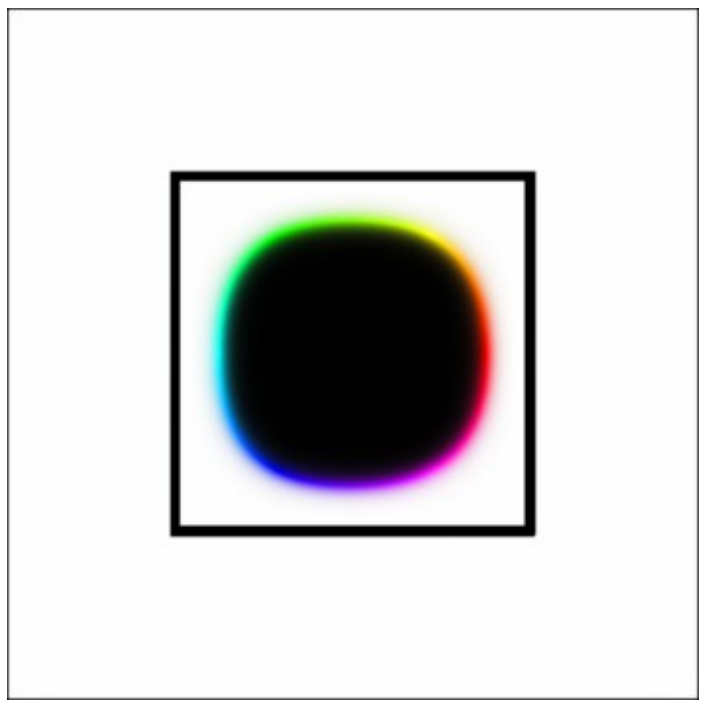<br>R= 198.60 nm |
| $t = T + 20\text{ns}$ (smallest skyrmion) | 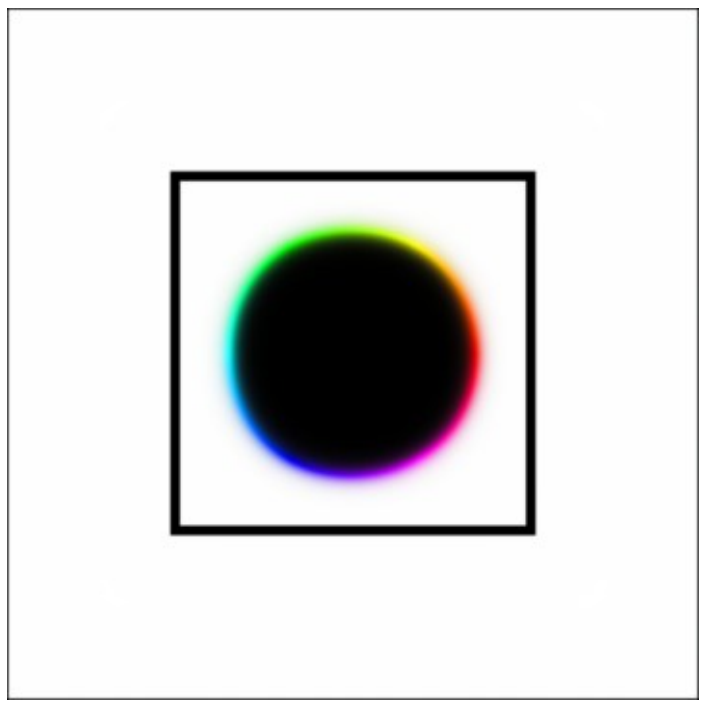<br>R= 178.78 nm | 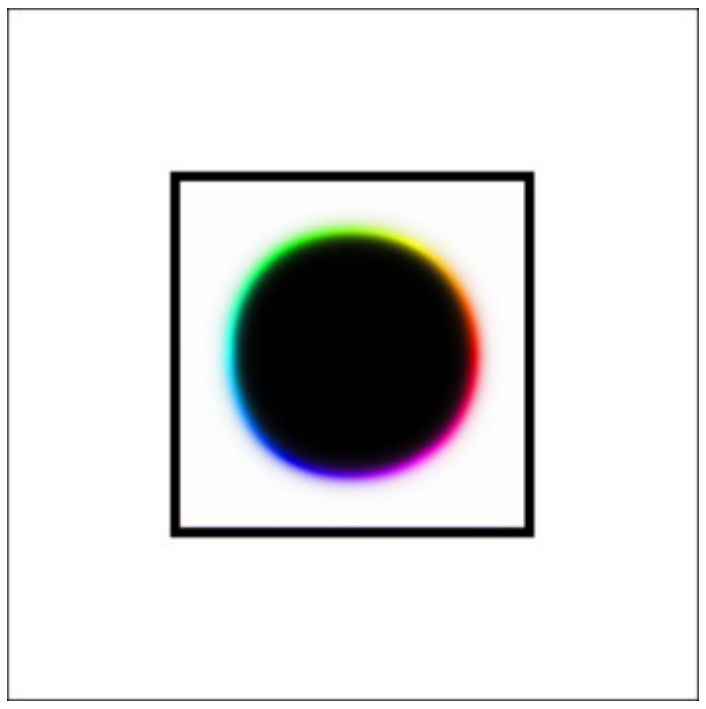<br>R= 178.53 nm |
| $t = T + 40\text{ns}$ (largest skyrmion, repeated) | 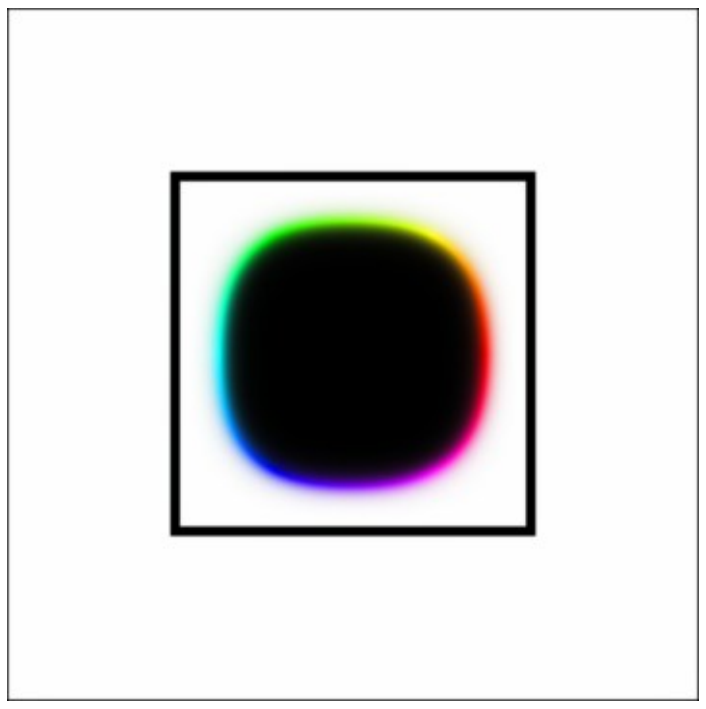<br>R= 198.28 nm | 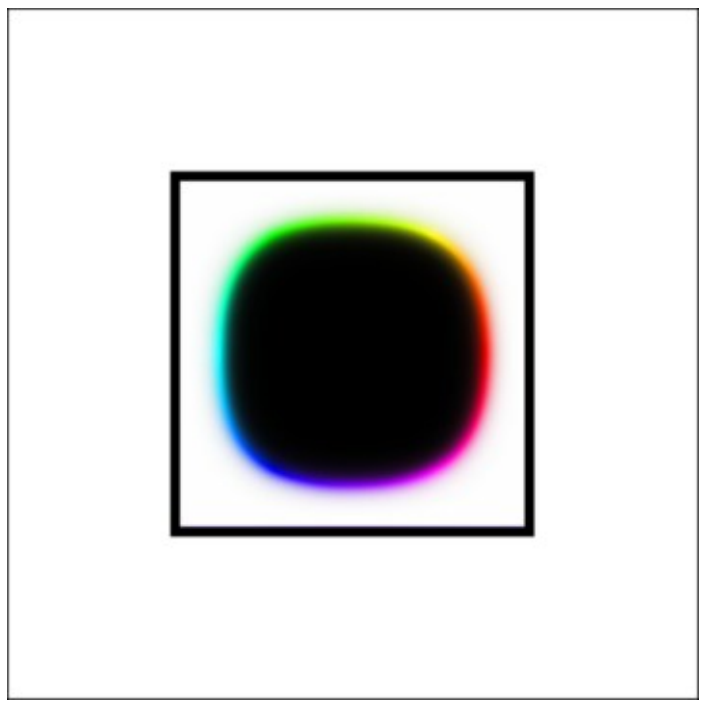<br>R= 198.48nm |

Fig. 3: Skyrmion dynamics predicted by FNO for 25 MHz drive frequency ($f_5$)

Here the FNO progressively predicts next magnetization state using its own prediction at the previous step. Hence, it has an accumulated error. To quantitatively justify the number of acceptable rollout steps, we introduced a domain-wall-specific stability criterion based on the spatial gradient of the magnetization which we name domain wall-IoU (defined in methods section).

## Domain-wall fidelity and autoregressive prediction horizon

During the evaluation of autoregressive predictions, we observed that noticeable deviations in the FNO predicted skyrmion domain-wall structure could occur while the global mean squared error (MSE) remained relatively low. This is because the domain wall occupies only a small portion of the computational domain, and localized structural errors can therefore be masked by the predominantly uniform magnetization regions at the core of skyrmion and outside it. Thus, MSE alone may not adequately capture the fidelity of the predicted domain-wall structure. To address this limitation, we introduce a domain-wall fidelity based criterion (Fig. 4) to identify structural deviations and quantify the reliable autoregressive prediction horizon.

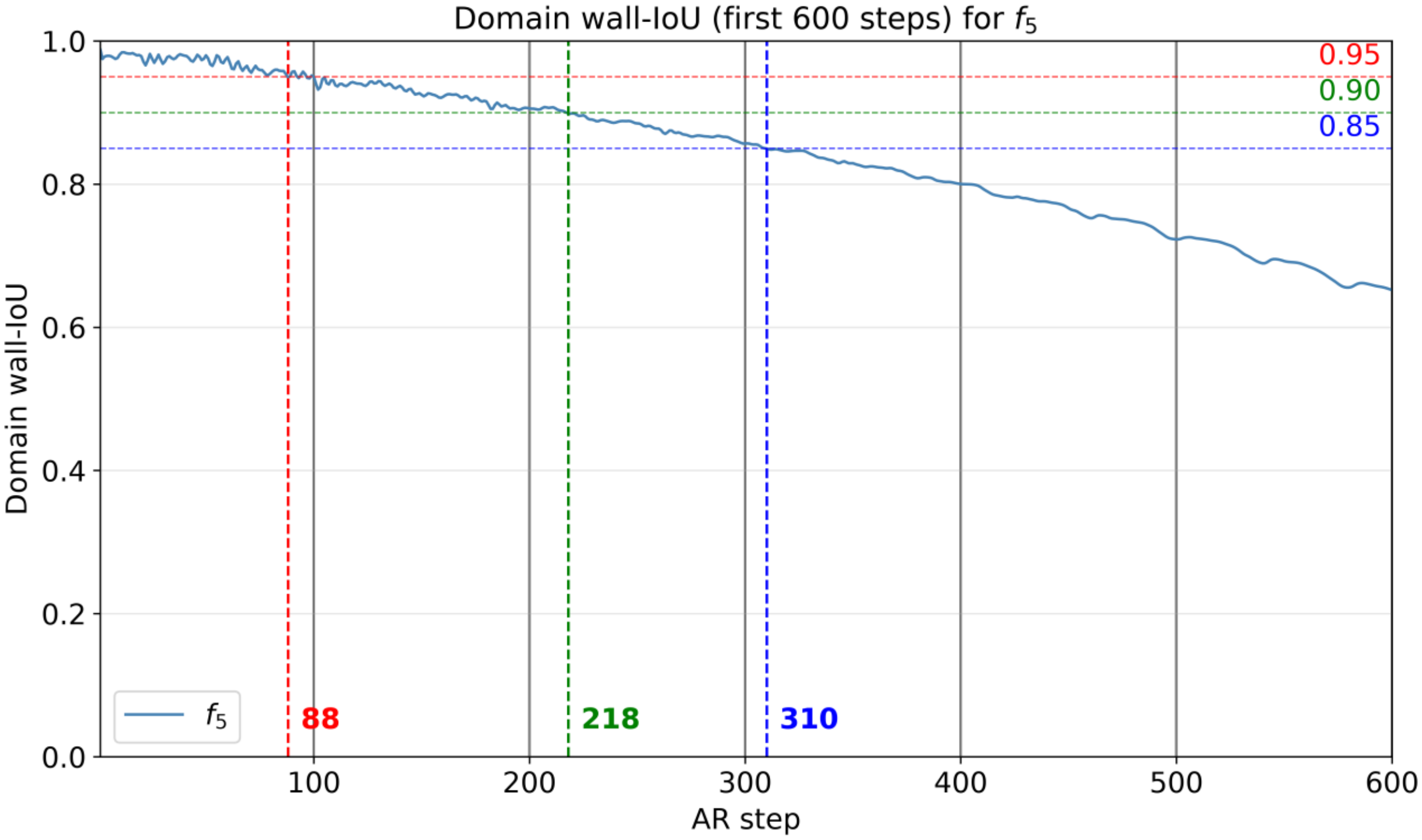

Fig. 4: rollout fidelity assessment for $f_5$ with domain wall-IoU

For autoregressive rollout, the domain wall-IoU crosses 0.95, 0.90 and 0.85 threshold lines at 88, 218 and 310 steps respectively for $f_5$. An IoU threshold of 0.90 was selected empirically based on visual agreement of the predicted skyrmion domain-wall structure with the MuMax3 reference. The domain wall-IoU of 0.90 was reached at 218 and 161 rollout steps for $f_5$ and $f_6$, respectively.

Within these autoregressive rollout ranges, the skyrmion radius, topological charge, and total magnetic energy were evaluated within the inner mask region.

## Skyrmion radius

The radius[34] is calculated with the following equations:

$$A = c^2 \sum\nolimits_{(x,y)} \epsilon \Omega \, \mathbb{I} \, [m_z (x, y) < 0] \tag{4}$$

$$r = \sqrt{\frac{A}{\pi}} \tag{5}$$

Here $r$ is skyrmion radius, $A$ is the area of the skyrmion core, $c$ is the simulation cell size, $\Omega$ denotes the simulated geometry (the set of grid cells comprising the magnetic material), $I$ the indicator function and the sum counts the number of cells within $\Omega$ satisfying $m_z (\mathrm{x}, \mathrm{y}) < 0$; the defining condition for the skyrmion core region. We computed the radius of skyrmion from the inner mask region (explained in Methods section). The corresponding skyrmion radius plots for $\mathrm{f}_5$ and $\mathrm{f}_6$ are presented at Fig. 5.

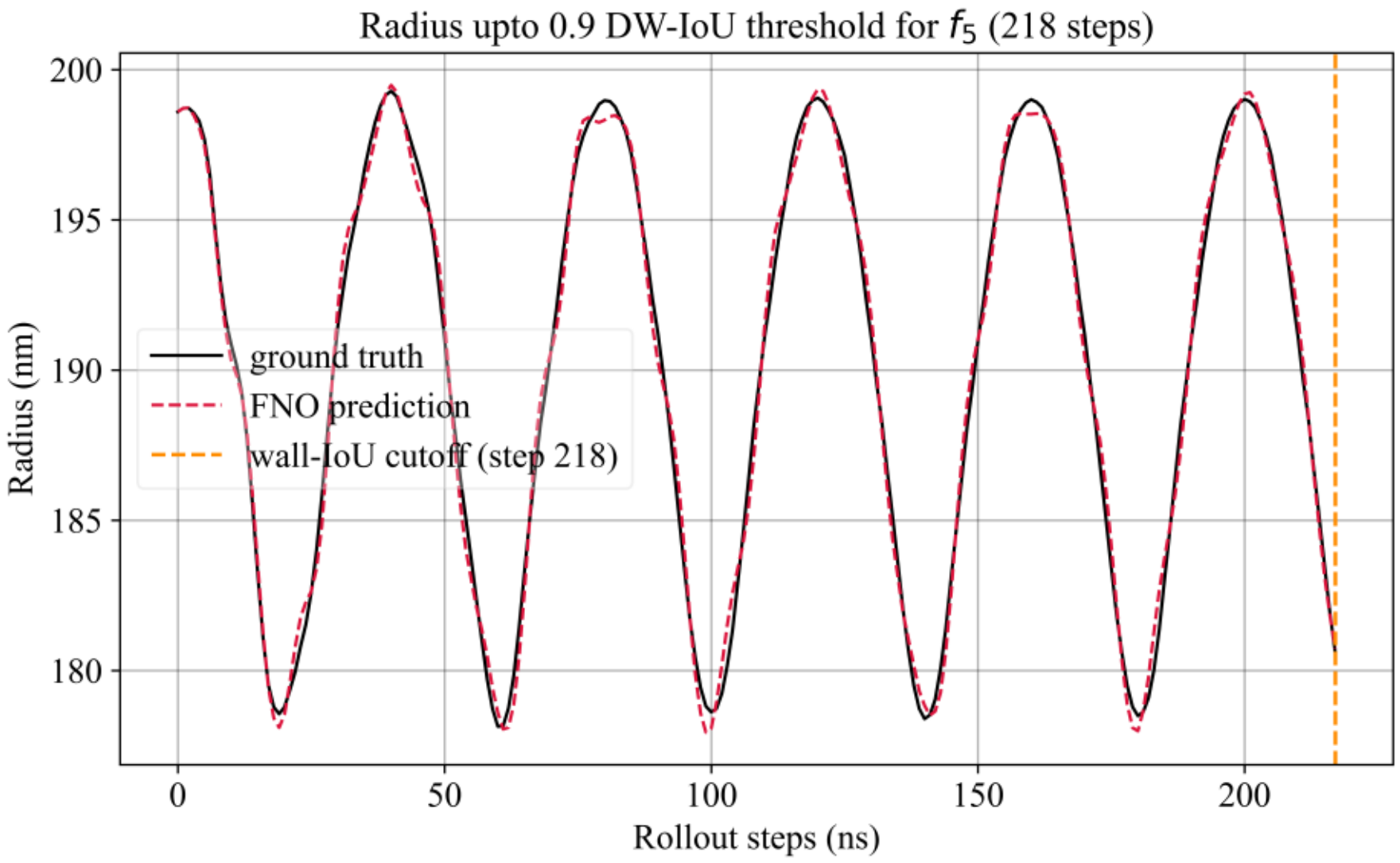

(a) Rollout fidelity assessment with skyrmion radius for $f_5$

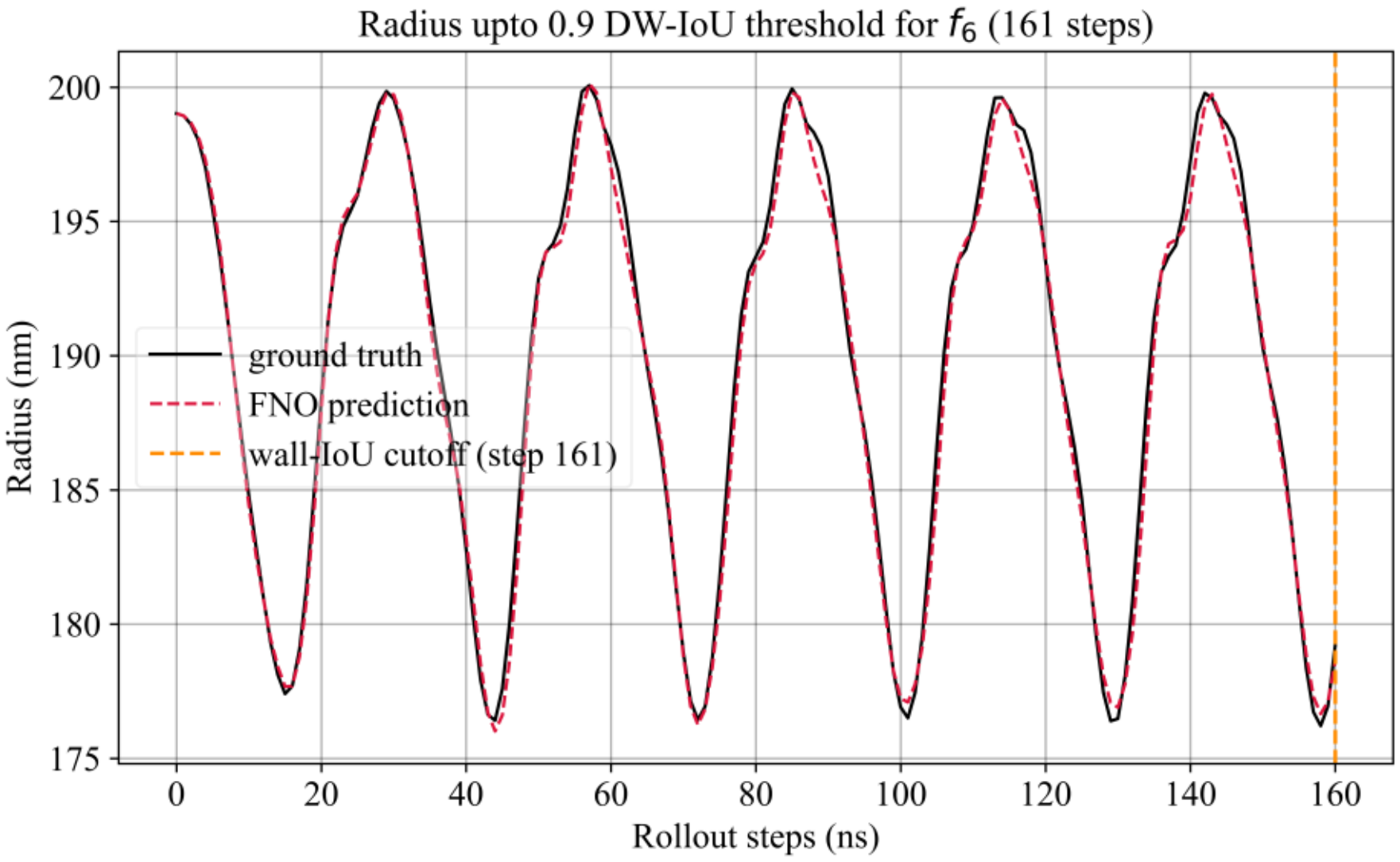

(b) Rollout fidelity assessment with skyrmion radius for $f_6$

Fig. 5: Rollout fidelity assessment with radius for $f_5$ and $f_6$

Within the mentioned rollout horizon, the FNO-predicted skyrmion radius tracks MuMax3 ground truth with a mean absolute percentage error (MAPE) of 0.24% ± 0.16% ($f_5$) and 0.27% ± 0.22% ($f_6$). Small deviations progressively accumulate during autoregressive prediction, although the predicted radius remains in close agreement with the MuMax3 reference within the defined horizons.

## Topological charge

Physically, the topological charge[19], Q counts the number of times magnetization wraps the unit sphere across the two-dimensional texture and is quantized to $Q = \pm 1$ for an isolated skyrmion[19]. It is a topological invariant that is preserved under continuous deformation of the texture. The temporal evolution of topological charge, $Q(t)$ is obtained from the following expression[19]:

$$Q(t) = \frac{1}{4\pi} \iint \vec{m}(t) \cdot \left( \frac{\partial \vec{m}(t)}{\partial x} \times \frac{\partial \vec{m}(t)}{\partial y} \right) \, dx \, dy \tag{6}$$

Here $\vec{m}(t)$ represents the unit (normalized) magnetization vector field at time $t$, and $\frac{\partial \vec{m}(t)}{\partial x}$ and $\frac{\partial \vec{m}(t)}{\partial x}$ denote its partial derivatives with respect to the in-plane coordinates $x$ and $y$ respectively.

Plots of topological charge for $f_5$ and $f_6$ are presented at Fig. 6.

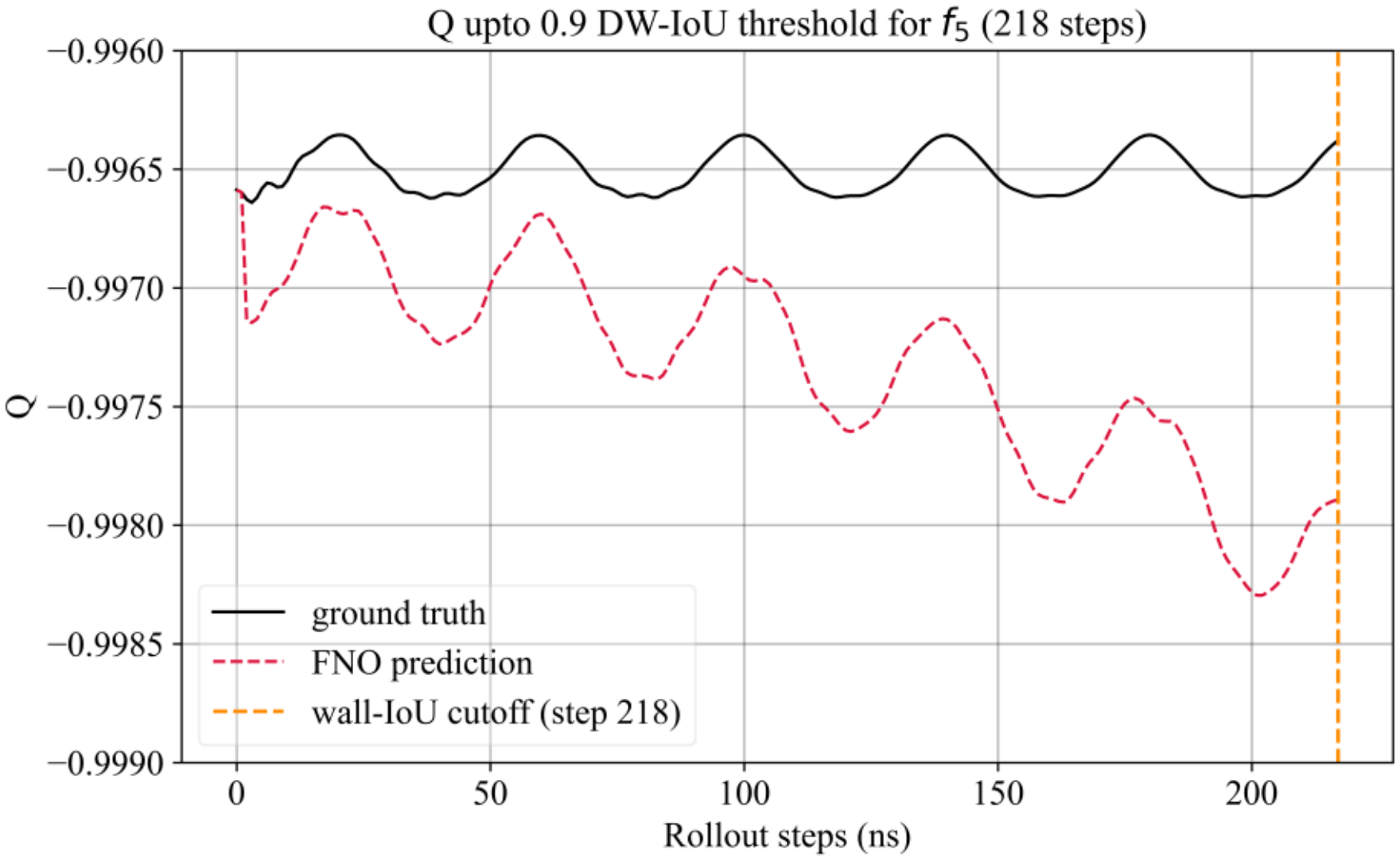

(a) Rollout fidelity assessment with skyrmion $Q$ for $f_5$

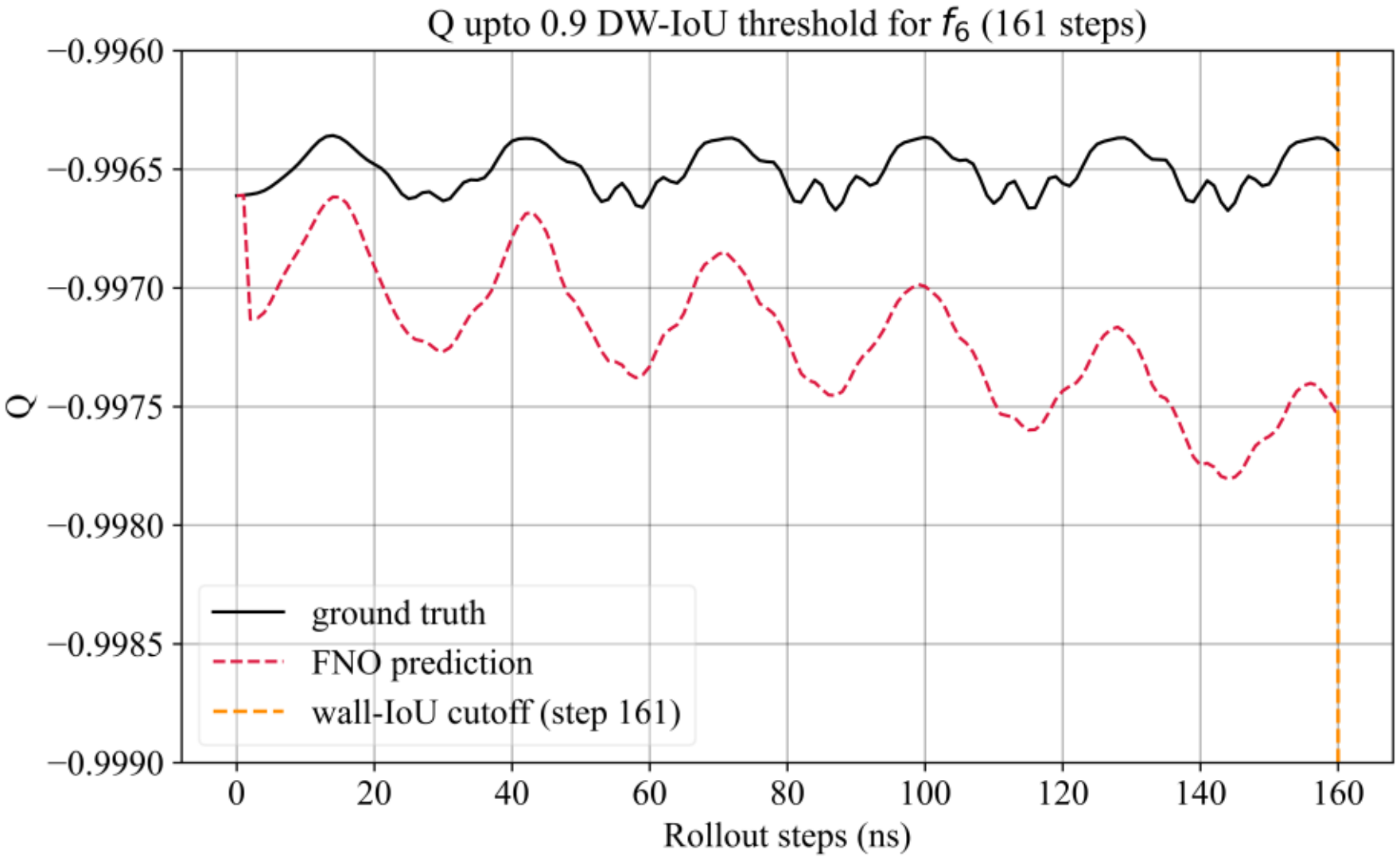

(b) Rollout fidelity assessment with skyrmion $Q$ for $f_6$

Fig. 6: rollout fidelity assessment with topological charge for $f_5$ and $f_6$

Within the defined rollout window, the FNO-predicted topological charge $Q$ tracks ground truth with a mean absolute percentage error (MAPE) of 0.08% ± 0.04% (f5) and 0.07% ± 0.03% (f6). We observe a slight downward bias in the FNO-predicted topological charge. However, the deviation remains small throughout the defined rollout window, as reflected by the low MAPE.

## Total magnetic energy

We considered four standard micromagnetic energy components in computing the total energy: exchange $E_{exch}$, anisotropy $E_{anis}$, demagnetization $E_{demag}$[5] and Dzyaloshinskii–Moriya $E_{DMI}$[3].

The demagnetization term was computed using OOMMF[35]. The resulting total energy is computed by summing the four energy components:

$$E_{total} = E_{exch} + E_{DMI} + E_{anis} + E_{demag} \tag{7}$$

Plots of total energy for $f_5$ and $f_6$ are presented at Fig. 7.

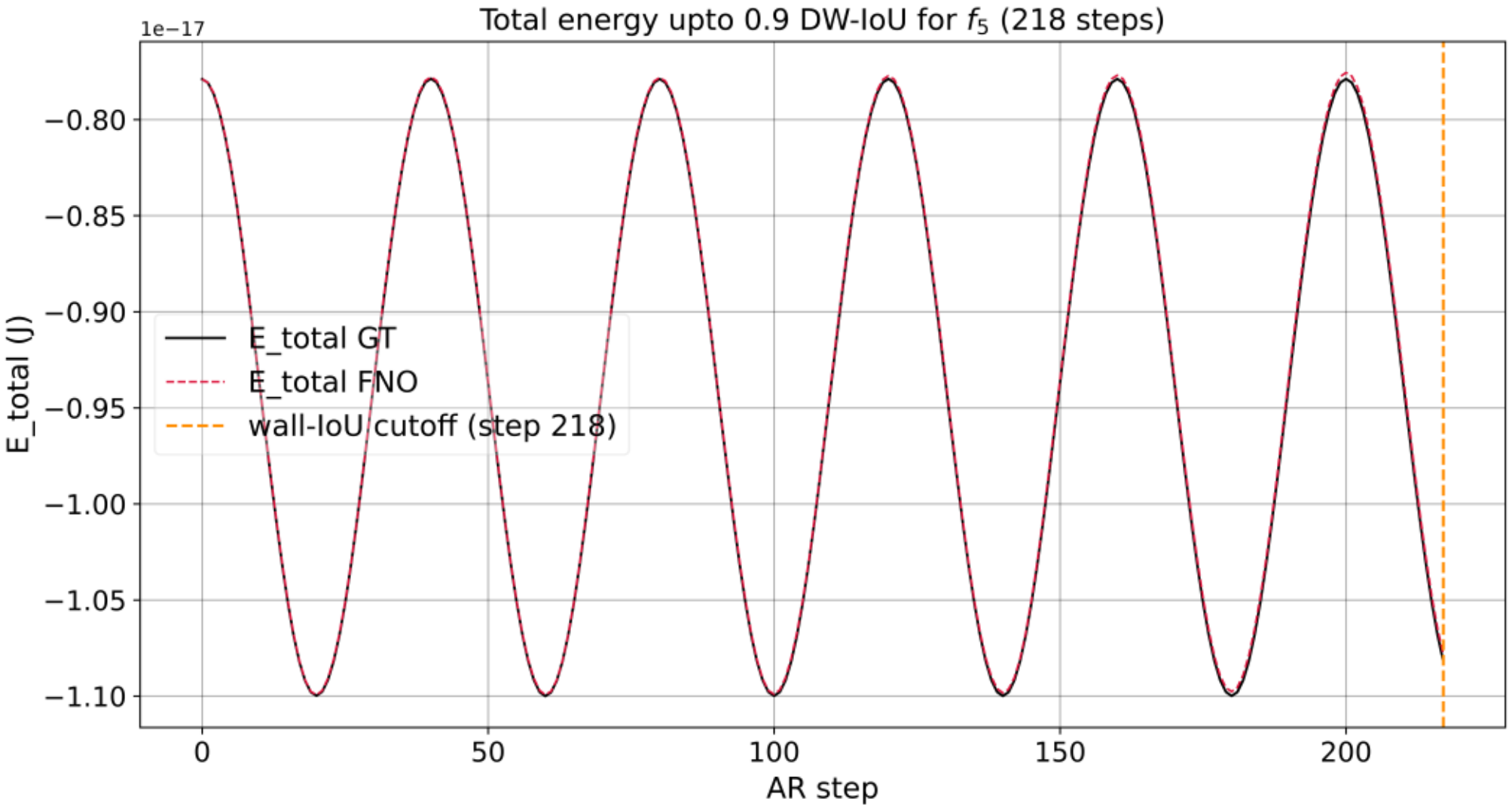

(a) Rollout fidelity assessment with skyrmion total energy for $f_5$

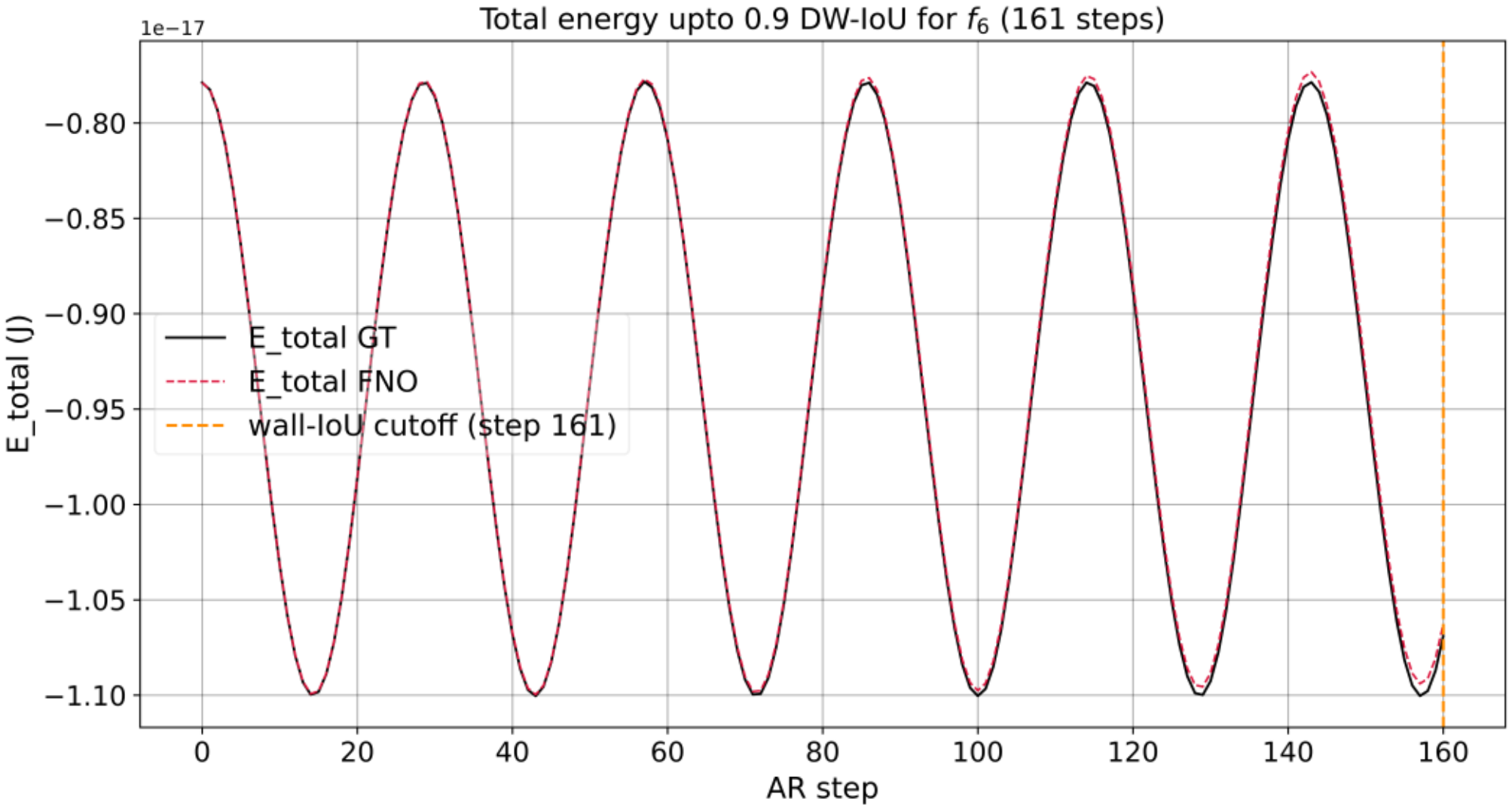

(b) Rollout fidelity assessment with skyrmion total energy for $f_6$

Fig. 7: rollout fidelity assessment with total energy for $f_5$ and $f_6$

Within the rollout window, the FNO-predicted total magnetic energy tracks ground truth with a mean absolute percentage error (MAPE) of 0.16% ± 0.11% ($f_5$) and 0.25% ± 0.19% ($f_6$).

## Exploratory Evaluation Beyond the Training Frequency Range

The surrogate was further evaluated at 50 MHz, an excitation frequency beyond the training range. The domain wall-IoU reached the 0.90 threshold after 68 autoregressive time steps. The skyrmion radius and topological charge are depicted at Fig. 8.

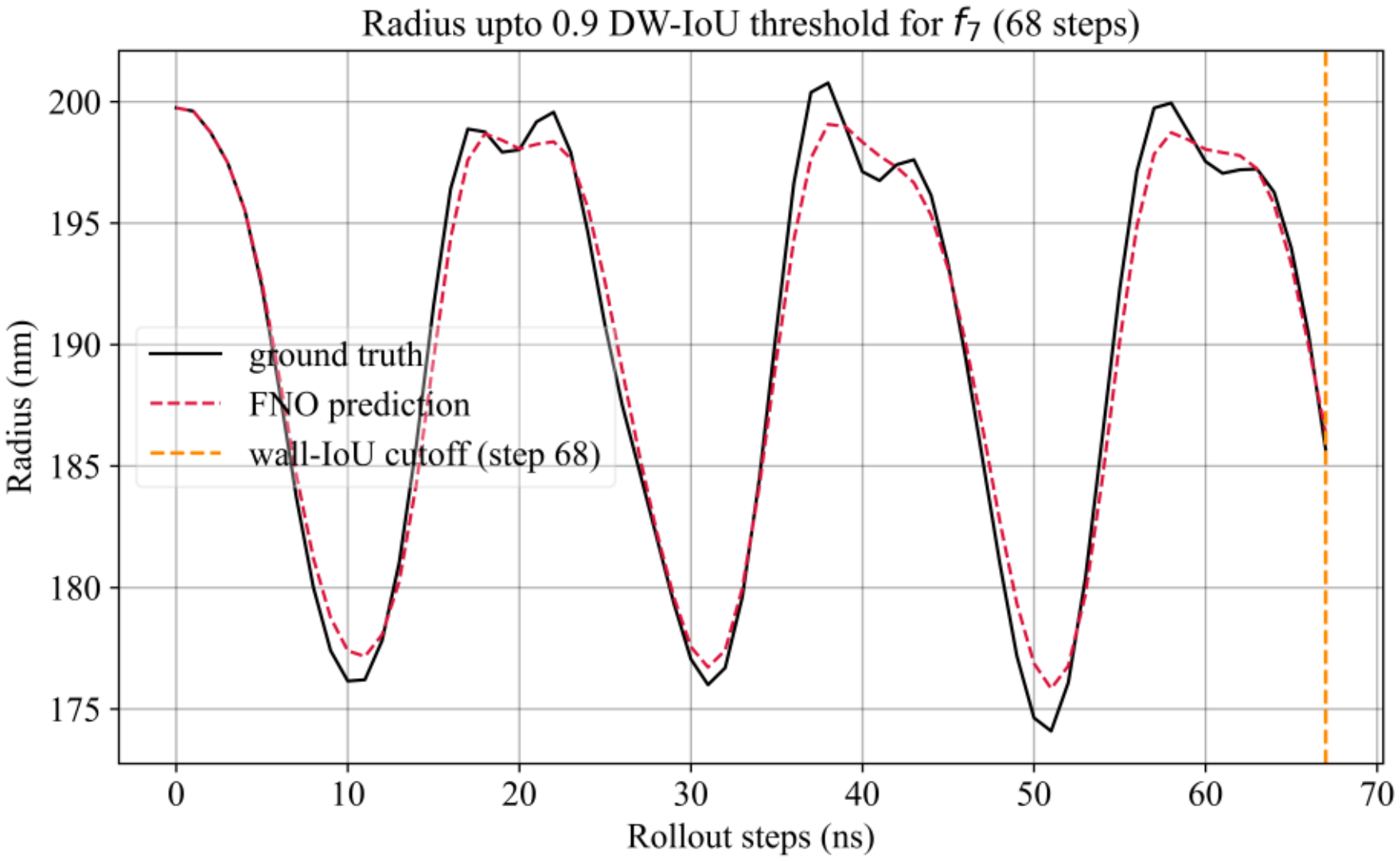

(a) Rollout fidelity assessment with skyrmion radius for $f_7$

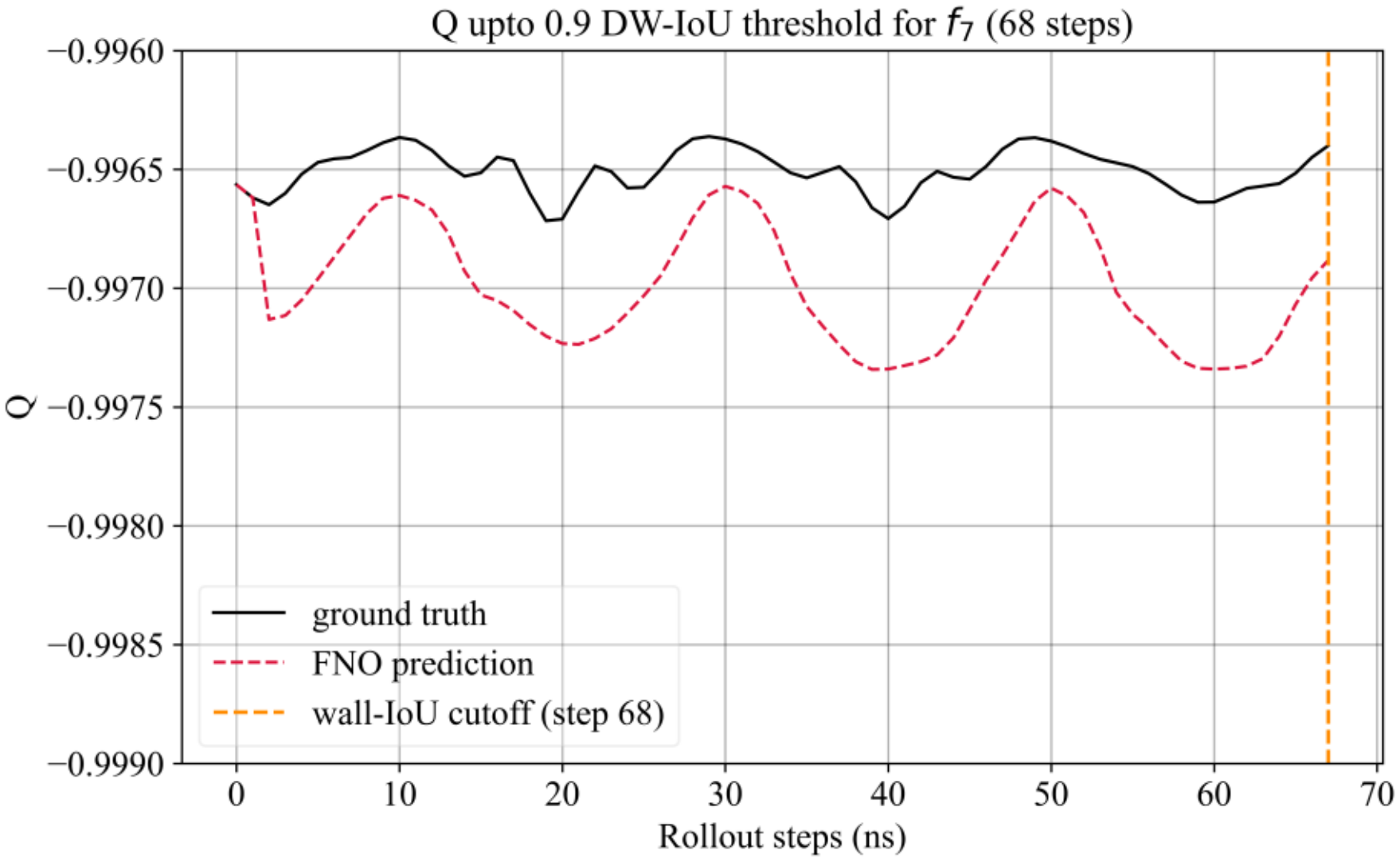

(b) Rollout fidelity assessment with skyrmion topological charge for $f_7$

Fig. 8: Rollout fidelity assessment with (a) radius, (b) topological charge for $f_7$

Within the rollout window, the FNO-predicted skyrmion radius and topological charge $Q$ track ground truth with mean absolute percentage errors (MAPE) of 0.49% ± 0.37% and 0.05% ± 0.02%, respectively. Although the predicted radius exhibited larger deviations from the MuMax3 reference than those observed at the interpolation frequencies, the extrapolation results provide an assessment of the model's ability to reproduce skyrmion dynamics beyond its training range.

### Computational Performance

The computational performance of the proposed FNO surrogate was evaluated against MuMax3 using an NVIDIA RTX A6000 GPU. MuMax3 required 37 h 8 min (133,680 s) to simulate 6000 ns of magnetization dynamics, whereas the FNO surrogate predicted 2000 ns of magnetization dynamics in 186 s. The corresponding average execution times were 22.28 s/ns for MuMax3 and 0.093 s/ns for the FNO surrogate. Based on these average execution times, the proposed FNO surrogate achieves an approximately 240× speedup over MuMax3, as summarized in Table 1.

Table 1: Computational Performance

| Metric | MuMax3 | FNO surrogate |
| --- | --- | --- |
| Magnetization time simulated | 6000 ns | 2000 ns |
| Total simulation run time | 37 hours 8 minutes or 133,680 seconds | 186 seconds |
| Average time per 1ns simulation | 22.28 sec | 0.093 sec |
| Hardware | NVIDIA RTX A6000 | NVIDIA RTX A6000 |

The speedup is calculated as,

$$\text{Speedup} = \frac{\text{Average time per 1ns simulation for Mumax3}}{\text{Average time per 1ns simulation for FNO}} \approx 240 \tag{8}$$

It is worth noting that MuMax3 operated on the full computational domain of $1000\ nm \times 1000\ nm \times 1\ nm$, whereas the FNO operated only on the inner mask region of $500\ nm \times 498\ nm \times 1\ nm$, which confines the skyrmion evolution (detailed in Methods section).

## Discussion

We have presented a Fourier neural operator surrogate for skyrmion breathing in response to sinusoidal perpendicular uniaxial anisotropy driven by voltage-generated localized strain. The proposed surrogate model predicts the full magnetization field and advances it autoregressively without requiring any micromagnetic solver. The surrogate model was tested on unseen excitation frequencies and predictions of skyrmion breathing magnetization were validated against MuMax3 using skyrmion radius, topological charge and energy.

Within the defined rollout horizons, the FNO predictions closely matched the MuMax3 ground truth with MAPE values of 0.24% ± 0.16% and 0.27% ± 0.22% for skyrmion radius, 0.08% ± 0.04% and 0.07% ± 0.03% for topological charge, and 0.16% ± 0.11% and 0.25% ± 0.19% for total magnetic energy at two unseen frequencies, $f_5$ (25 MHz) and $f_6$ (35 MHz) respectively. The model achieved a **240× computational speedup** over MuMax3 using an NVIDIA RTX A6000 GPU.

Furthermore, we introduced a domain-wall-based physics-informed machine learning approach to improve magnetic structure preservation during autoregressive prediction. A complementary IoU-based criterion was developed to quantify domain-wall fidelity and determine reliable prediction horizons.

This study does not consider thermal fluctuations. Incorporating thermal noise and extending the approach to multidimensional parameter sweeps remain important directions for future work. Overall, the proposed FNO based surrogate model provides a fast and efficient approach for full-field magnetization prediction and has the potential to significantly accelerate micromagnetic modeling.

## Methods

### Skyrmion breathing dynamics under test

For skyrmion breathing dynamics we considered a thin-film skyrmion in a heavy-metal (HM)/CoFeB/MgO/CoFeB magnetic tunnel junction stack. The HM/CoFeB interface provides the Dzyaloshinskii–Moriya interaction (DMI), and the CoFeB/MgO interface provides the perpendicular magnetic anisotropy (PMA)- the two ingredients that stabilize an interfacial skyrmion[24]. The material parameters are listed in Table 2.

Table 2: Material parameters[24]

| Parameter | Value |
| --- | --- |
| Saturation magnetization ($M_s$) | $1.3 \times 10^{6}$ A/m |
| Exchange stiffness ($A_{ex}$) | $15 \times 10^{-12}$ J/m |
| DMI | $0.65 \times 10^{-3}$ $J/m^2$ |
| Damping coefficient | 0.01 |

For the above mentioned parameters, exchange length, $l_{ex}$ is obtained with the following expression[36,37] at Eq. 9.

$$l_{ex} = \sqrt{\frac{2A_{ex}}{\mu_0 . {M_s}^2}} \tag{9}$$

We find $l_{ex}$ to be 3.76 nm. Accordingly, MuMax3 grid size was selected $2\ nm \times 2nm \times 1nm$.

## Geometric mask and setting region of interest for FNO

We considered an isolated skyrmion on a discontinuous single layer thin film (Figs. 1 and 2). The substrate dimension was $1000\ nm \times 1000\ nm \times 1\ nm$. The skyrmion was confined within a non-magnetic rectangular strip of ~13 nm thickness. The inner two-dimensional rectangle where the skyrmion was allowed to evolve is $500\ nm \times 498\ nm$ or $250 \times 249$ grid cells. This region was designated as the inner mask. To reduce training memory requirements, the FNO computational domain was restricted to this localized region rather than the full simulation domain. To mitigate FFT-related boundary artifacts associated with periodic boundary conditions, the inner mask was padded by 8 grid cells in each direction and cropped to a square 265 × 265 grid, defining the region of interest (ROI) provided as input to the FNO. The FNO operates on the entire ROI, while only the predictions within the inner mask (250 × 249 grid cells) are considered when evaluating surrogate performance.

## Design of the FNO

Micromagnetic grid data are provided to the FNO as sequential frames which predicts the next time step magnetization vector field. The FNO receives a 9-channel input data comprising two vector fields and three scalar channels. The vector fields $\vec{m}(t)$ and $\Delta\vec{m}(t)$ contribute six channels: $m_x(t)$, $m_y(t)$, $m_z(t)$, $\Delta m_x(t)$, $\Delta m_y(t)$ and $\Delta m_z(t)$. The three scalar channels are $K_u(t)$, $\Delta K_u(t)$ and ROI. Here $\vec{m}(t)$ represents current magnetization while $\Delta\vec{m}(t)$ or magnetization increment is obtained by subtracting previous magnetization state from current state. Similarly $K_u(t)$ provides current uniaxial anisotropy data while $\Delta K_u(t)$ is obtained by subtracting previous state from current state. Hence, these increments provide temporal evolution information. It is worth noting that MuMax3 requires only the current frame to compute the next time step, whereas the proposed FNO uses two frames for rollout. The architecture of the FNO is illustrated at Fig. 9. We considered 64 Fourier modes in the spectral layers of the FNO which it is consistent with the domain-wall width[38] calculated for perpendicular-anisotropy thin films using material parameters of this work.

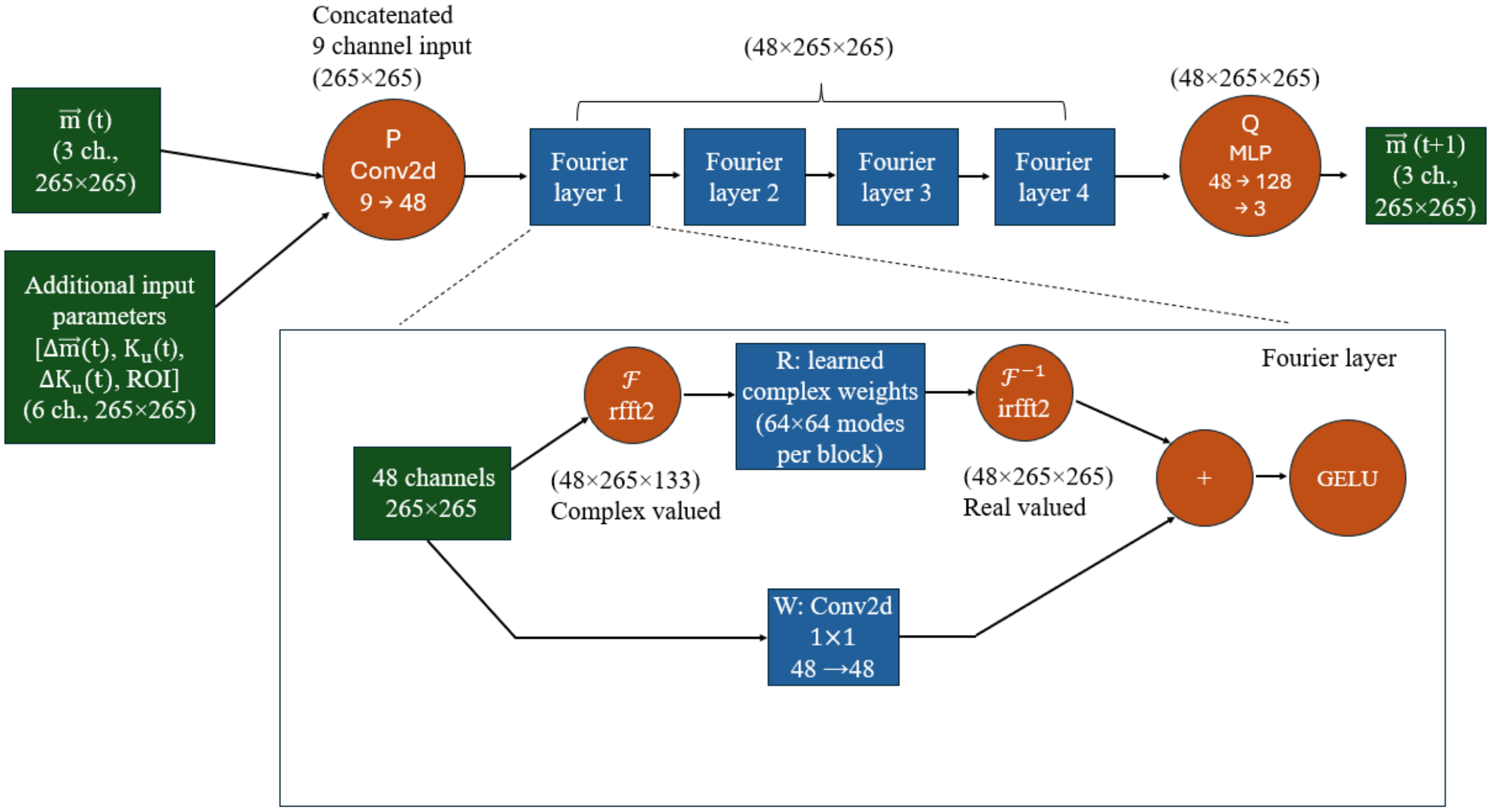

Fig. 9: Architecture of the whole FNO

The pseudocode for the FNO is as follows:

Algorithm 1: Implementation of FNO

```
Throughout, x ∈ ℝ^(B×C×H×W) denotes a feature map with batch size B,
spatial resolution H×W, and C channels.

Initialize FNO2d(in_ch=9, out_ch=3, modes=64, width=48, depth=4)
optimizer ← AdamW(θ, lr), scheduler ← CosineAnnealingLR

procedure FNO2d(x)                          ⊳ x ∈ ℝ^(B×in_ch×H×W)
  h   ← Conv1×1_P(x)                        ⊳ fc0: in_ch=9 → width=48
  for l = 1 … depth do
    h ← GELU( SpectralConv2d(h, modes) + Conv1×1_l(h) )
  end for
  h   ← GELU( Conv1×1_Q1(h) )               ⊳ fc1: width=48 → 128
  out ← Conv1×1_Q2(h)                       ⊳ fc2: 128 → out_ch=3
  return out                                ⊳ out ∈ ℝ^(B×out_ch×H×W)
end procedure

function SpectralConv2d(x, modes)           ⊳ x ∈ ℝ^(B×width×H×W)
  X ← rFFT2(x)                              ⊳ X ∈ ℂ^(B×width×H×(W/2+1))
  Out ← 0                                   ⊳ zero-init; truncates all modes beyond m1,m2
```

```
    m1 ← min(modes, H/2)
    m2 ← min(modes, W/2 + 1)
    Out[:,:,:m1,:m2]  ← X[:,:,:m1,:m2]  ⊗ weight_pos[:,:,:m1,:m2]
    Out[:,:,-m1:,:m2] ← X[:,:,-m1:,:m2] ⊗ weight_neg[:,:,:m1,:m2]
    x' ← irFFT2(Out, s=(H,W))
    return x'
end function

⊗ denotes a channel-mixing contraction (per-mode complex matrix
multiplication across input/output channels), not an elementwise product.
```

## Training algorithm

To improve long-term autoregressive prediction stability, a progressive multi-stage training strategy was adopted[39–41]. Initially the FNO was trained to make single step prediction to learn skyrmion breathing dynamics. The model was then successively retrained using 10-step and 50-step prediction horizons to progressively improve long-term autoregressive prediction performance.

## Single step training

We train the operator in a teacher forced, single step regime, where every input is obtained from the ground truth micromagnetic frames. The network learns to predict magnetization at the next time step, $\vec{m}(t+1)$ using the magnetization configurations at the two preceding time steps, $\vec{m}(t)$ and $\vec{m}(t-1)$. All operations below are applied pointwise across the field, with mean and standard deviation computed over the inner mask region across the training segment.

The eight time-varying input channels to the FNO were statistically normalized before training. The mean and standard deviation were calculated independently for each channel. Normalization was restricted to the inner mask region. The normalized inputs were obtained as follows:

$$\Delta\vec{m}(t) = \vec{m}(t) - \vec{m}(t-1) \tag{10}$$

$$\vec{m}_{norm}(t) = \frac{\vec{m}(t) - \vec{m}_{mean}}{\vec{m}_{std}} \tag{11}$$

$$\Delta\vec{m}_{norm}(t) = \frac{\Delta\vec{m}(t) - \Delta\vec{m}_{mean}}{\Delta\vec{m}_{std}} \tag{12}$$

$$\Delta K_u(t) = K_u(t) - K_u(t-1) \tag{13}$$

$$K_{u_norm}(t) = \frac{K_u(t) - K_{u_{mean}}}{K_{u_{std}}} \tag{14}$$

$$\Delta K_{u_norm}(t) = \frac{\Delta K_u(t) - \Delta K_{u_{mean}}}{\Delta K_{u_{std}}} \tag{15}$$

The normalized input channels within the inner mask region are transmitted into the FNO, which predicts the statistically normalized magnetization increment for the next time step, $\Delta \vec{m}_{pred_norm}(t+1)$.

$$\begin{aligned} &\Delta \vec{m}_{pred_norm}(t+1) \\ &= FNO\ (\vec{m}_{norm}(t), \Delta \vec{m}_{norm}(t), K_{u_norm}(t), \Delta K_{u_norm}(t), inner\ mask) \end{aligned} \tag{16}$$

Afterwards the next physical state is computed:

$$\vec{m}_{phys}(t+1) = \vec{m}(t) + \left\{ \Delta \vec{m}_{pred_norm}(t+1) \odot \Delta \vec{m}_{std} \right\} + \Delta \vec{m}_{mean} \tag{17}$$

Here $\odot$ denotes the elementwise (Hadamard) product.

It is intended that magnitude of the FNO predicted physical state, $\vec{m}_{phys}(t+1)$ approaches unity since the final magnetization prediction must satisfy unity magnitude. Hence the loss function incorporates a unity penalty, $L_{unity}$ for deviation from unity, which is calculated by the following equation.

$$L_{unity} = \frac{\sum_{inner\ mask} (|\vec{m}_{phys}(t+1)| - 1)^2}{N_{inner\ mask}} \tag{18}$$

Here $N_{inner\ mask}$ is the number of grid points in inner mask region.

The final predicted magnetization is calculated with hard unity magnitude imposition:

$$\vec{m}_{predicted}(t+1) = \frac{\vec{m}_{phys}(t+1)}{||\vec{m}_{phys}(t+1)||} \tag{19}$$

The principal error component, the mean squared error or MSE loss, $L_{MSE}$ is calculated by comparing predicted magnetization with true magnetization at next time step using the following equation.

$$L_{MSE} = \frac{\sum_{inner\ mask} |\vec{m}_{predicted}(t+1) - \vec{m}(t+1)|^2}{N_{inner\ mask} \times 3} \tag{20}$$

We also considered a physics-based loss. For micromagnetic structures such as skyrmions, the highest priority regions for magnetization dynamics prediction are at the domain wall boundary where magnetization transitions take place. Any error in this region can accumulate fast and attenuate the rollout accuracy. Hence we utilized gradient squared field (Eq. 21) which provides a qualitative representation of the exchange energy density and exhibits its highest values near domain-wall boundaries.

$$G^2(x,y) = |\nabla m_x|^2 + |\nabla m_y|^2 + |\nabla m_z|^2 \tag{21}$$

The simulated geometry is a single-layer thin film, so we considered spatial derivatives only in the in-plane (x, y) directions, with $\nabla \equiv (\partial/\partial x, \partial/\partial y)$ denoting the in-plane gradient operator. The domain wall fidelity loss, $L_{DW}$ over the inner mask region is calculated by the following equation:

$$L_{DW} = \frac{\sum_{inner\ mask}[w.({G_{pred}}^2 - {G_{GT}}^2)^2]}{\sum_{inner\ mask} w} \tag{22}$$

$$\text{Here, } w = max({G_{pred}}^2, {G_{GT}}^2) \tag{23}$$

Here, the subscripts pred and GT denote the predicted and ground-truth magnetization fields respectively, with their corresponding spatial gradients evaluated over the inner mask region. This formulation enables penalization of both a suppressed domain wall ($w$ dominated by ${G_{GT}}^2$) and a spurious wall ($w$ dominated by ${G_{pred}}^2$).

Finally, we calculated total loss $L$, by combining all loss components.

$$L = L_{MSE} + \alpha \times L_{unity} + \beta \times L_{DW} \tag{24}$$

Here, $\alpha$ and $\beta$ denote the respective weights assigned to the unity penalty and domain-wall fidelity losses. The model parameters are subsequently updated using the AdamW optimizer[42] :

$$W_{new} = AdamW\ (W_{old,}\ \nabla_W L, \eta) \tag{25}$$

Here $\eta$ is learning rate.

## Autoregressive roll out:

After pretraining the FNO with single step prediction (k=1), we progressively trained it for longer prediction horizons in two stages, with k=10 and k=50 steps. The predicted statistically normalized magnetization increment for the $i$-th autoregressive rollout step, $\Delta\vec{m}_{pred_norm}(t+i)$ is expressed as follows:

$$\begin{aligned}\Delta\vec{m}_{pred_norm}(t+i) = FNO(&\vec{m}_{pred_norm}(t+i-1), \Delta\vec{m}_{pred_norm}(t+i-1), \\ &K_{u_norm}(t+i-1), \Delta K_{u_norm}(t+i-1), inner\ mask)\end{aligned} \tag{26}$$

Afterwards, Eqs. (17) and (19) are used to predict magnetization for the $i$-th sep.

During training, at each step of rollout the unity penalty loss, domain wall fidelity loss and the MSE loss are calculated. Total loss is computed as follows:

$$L = \frac{1}{k} \sum_{i=1}^{k} [L_{MSE}\,(t+i) + \alpha \times L_{unity}\,(t+i) + \beta \times L_{DW}\,(t+i)] \tag{27}$$

Eq. (25) is used to update the model parameters, as before. To reduce memory requirements during backpropagation through time (BPTT) in autoregressive training, we employed truncated BPTT with a window length of five time steps rather than backpropagating through the entire rollout. This truncation also helps mitigate the risk of vanishing or exploding gradients[43] during long autoregressive sequences.

The training loss curve for k=50 is provided at Fig. 10:

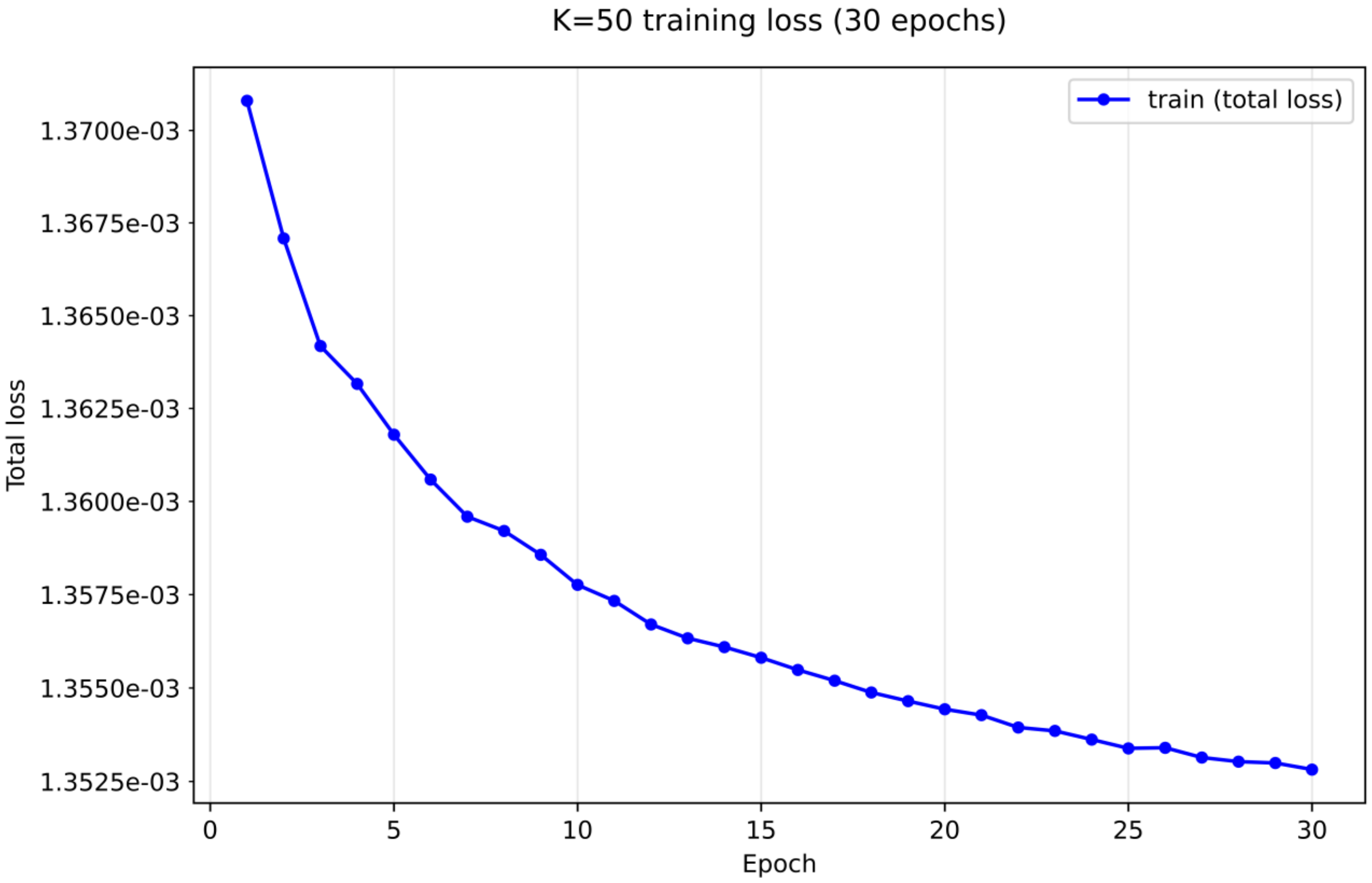

Fig. 10: Total loss for K=50 autoregressive rollout at training

## Training parameters

The training parameters for the three stages are summarized below at Table 3.

Table 3: Training parameters

| Stage | Number of epochs | unity penalty ($\alpha$) | dw-fidelity loss ($\beta$) | Initial learning rate |
| --- | --- | --- | --- | --- |
| Single (k=1) | 20 | $1 \times 10^{-2}$ | $1 \times 10^{-3}$ | $1 \times 10^{-3}$ |
| k=10 | 20 (with early stopping) | $1 \times 10^{-2}$ | $5 \times 10^{-2}$ | $2 \times 10^{-6}$ |
| k=50 | 30 | $1 \times 10^{-2}$ | $5 \times 10^{-2}$ | $2 \times 10^{-6}$ |

AdamW[42] was used for all training stages with a cosine annealing learning-rate scheduler[44]. The training configurations were determined through systematic evaluation to ensure training stability and autoregressive prediction accuracy.

## Domain wall-IoU for rollout length in inference

As mentioned in Results section, we introduced a domain-wall-specific stability criterion based on the spatial gradient of the magnetization named domain wall-IoU to quantitatively justify the number of acceptable rollout steps. For each predicted magnetization step, the gradients of magnetization for both predicted and ground truth magnetization fields were computed (Eq. 21) and normalized as $\widehat{\mathrm{G}}_{\mathrm{pred}}{}^2$ and $\widehat{\mathrm{G}}_{\mathrm{GT}}{}^2$ respectively:

$$\hat{G}_{pred}{}^2 = \frac{G_{pred}{}^2}{max(G_{pred}{}^2)} \tag{28}$$

$$\hat{G}_{GT}{}^2 = \frac{G_{GT}{}^2}{max(G_{GT}{}^2)} \tag{29}$$

Then soft intersection over union (IoU) was computed:

$$IoU_{soft} = \frac{\sum_{inner\ mask} min(\hat{G}_{pred}{}^2, \hat{G}_{GT}{}^2)}{\sum_{inner\ mask} max(\hat{G}_{pred}{}^2, \hat{G}_{GT}{}^2)} \tag{30}$$

This formulation enables a geometry-aware comparison of domain-wall boundaries where magnetization gradients are the largest. The soft IoU is inherently more sensitive to changes in domain wall sharpness, shape, and position since the gradient-squared field is concentrated at the domain wall and vanishes in the skyrmion core and uniform background. It can therefore detect subtle domain wall-fidelity degradation significantly earlier in the autoregressive rollout than whole-magnetization MSE.

## Data availability

A representative sample of the micromagnetic simulation data (20 OVF frames) used to train and evaluate the model in this work is available at Zenodo under DOI 10.5281/zenodo.24298049. The full dataset (4000 training and 2000 test frames) is not publicly deposited due to its large size.

## Code availability

The code used to implement and train the Fourier Neural Operator surrogate model presented in this work is available at https://github.com/PIML-Spintronics/FNO_skyrmion_breathing.

## Acknowledgment

S.S. and J.A. acknowledge support from the Central Virginia Node (CVN) of the Commonwealth Cyber Initiative (CCI) through its D2RI grants.